\documentclass[conference]{IEEEtran}
\usepackage{cite}
\usepackage{amsmath}
\usepackage{graphicx}
\usepackage{booktabs}
\usepackage[caption=false,font=footnotesize]{subfig}
\usepackage{multirow}
\usepackage{xcolor}
\usepackage{colortbl}
\definecolor{tabG}{HTML}{CDEBCB}\definecolor{tabY}{HTML}{FBEFB4}\definecolor{tabR}{HTML}{F6C9C6}
\usepackage{tikz}
\usepackage[T1]{fontenc}
\usepackage[scale=0.88,medium]{sourcecodepro}
\usepackage{listings}
\lstdefinelanguage{mgc}[]{Python}{
  morekeywords=[2]{kernel,tiles,pipeline,systolic,stage,sizes,l2,define,test,split,
    L1,single_buffer,multi_buffer,idma,load,store,wait,redmule,events,enqueue,
    commit_start,sync},
  morekeywords=[3]{fp16,GEMM,MATMUL,GLOBAL,ROW,COL}}
\newcommand{\mgc}{\lstinline[basicstyle=\ttfamily\color{blue}]}
\usetikzlibrary{positioning,fit,arrows.meta}
\usepackage[hidelinks]{hyperref}

\begin{document}

\title{MAGIA: An Open-Source Mesh-of-Tiles\\Platform for Edge Physical AI}

\author{

\IEEEauthorblockN{
Francesco~Conti\IEEEauthorrefmark{1}\IEEEauthorrefmark{2},
Lorenzo~Zuolo\IEEEauthorrefmark{2},
Alberto~Dequino\IEEEauthorrefmark{2},
Samuele~Colmi\IEEEauthorrefmark{2},\\
Yvan~Tortorella\IEEEauthorrefmark{2},
Angelo~Garofalo\IEEEauthorrefmark{1},
Alessandro~Nadalini\IEEEauthorrefmark{2},
Luca~Balboni\IEEEauthorrefmark{2},\\
Riccardo~Fiorani~Gallotta\IEEEauthorrefmark{1}\IEEEauthorrefmark{2},
Carlotta~Chiarini\IEEEauthorrefmark{2},
Niccol\`o~Giuliani\IEEEauthorrefmark{2},
Davide~Rossi\IEEEauthorrefmark{1}\IEEEauthorrefmark{2}
}

\IEEEauthorblockA{\IEEEauthorrefmark{1}University of Bologna, Italy;  \IEEEauthorrefmark{2}Fondazione Chips-IT, Italy}
}

\maketitle

\begin{abstract}
Emerging physical Artificial Intelligence (AI) workloads, such as vision-based robotics, require orders-of-magnitude higher performance than previous-generation Convolutional Neural Networks.
Mesh-of-tiles architectures with many clusters connected by a Network-on-Chip (NoC) have recently been popularised as an architectural paradigm to enable scale-out of existing architectures tailored for high energy efficiency.
Understanding the trade-offs in designing such systems is therefore necessary to enable sound choices from an early stage.
However, many existing mesh-of-tiles templates are closed-source, whereas most academic efforts focus on matrix multiplication performance.
In this work, our contributions are the following.
We introduce \textit{MAGIA}, an open, parametric, and scalable mesh-of-tiles architecture built on heterogeneous vector (RISC-V \texttt{Zve32d}) and tensor clusters.
We define a simple domain-specific language (DSL), called \textit{mgc}, that can be used to express parallelism and pipelining execution patterns on a mesh-of-tiles architecture in a compact, human-readable way.
We use \textit{mgc} to conduct an extensive design-space exploration of key MAGIA architectural parameters, such as tensor unit size, number of vector lanes, and NoC bandwidth, across complete networks from highly diverse computer vision and physical AI workloads.
\end{abstract}

\begin{IEEEkeywords}
Mesh-of-tiles, RISC-V, matrix engine, vector processor, network-on-chip, roofline, design-space exploration
\end{IEEEkeywords}

\section{Introduction}
\label{sec:intro}

Physical Artificial Intelligence (AI) and robotics are widely believed to constitute the ``next wave'' of evolution of AI technology, after the perceptive and generative AI waves of the last five years~\cite{liu2025embodiedsurvey}.
Physical AI is poorly suited to cloud-based computation as it is used in closed-loop applications, such as cyber-physical systems, that are highly sensitive to processing latency: therefore, physical AI needs to be edge AI~\cite{firoozi2025foundation}.
The emerging challenge is that physical AI algorithms require orders-of-magnitude more computation than the relatively simple Convolutional Neural Networks (CNNs) that drove the first edge AI wave, within the same power budget of the order of a few watts.
This remains an open problem~\cite{grover2026embodied,yu2025efficientvla,taherin2025crossplatform}.
To make matters worse, current-generation SoCs that are marketed for physical AI do not always show good performance scalability: for example, NVIDIA Thor has been shown to deliver only 40\% performance improvement compared to previous-generation Orin on MolmoAct-7B, despite having 5$\times$ more peak compute available~\cite{vishwanathan2026characterizing}.

Novel architectures for edge physical AI must tackle simultaneously \textit{hardware} scalability, to achieve high energy efficiency at a suitable performance point; and \textit{software} scalability to extract the maximum potential out of the hardware.
To tackle the former hardware scalability challenge, \textit{mesh-of-tiles} architectures based on replicated compute clusters connected through a network-on-chip (NoC) have become a popular solution in the data centre space, for designs with thermal design power (TDP) of the order of hundreds of watts~\cite{vasiljevic2021tenstorrent,lie2023cerebras}, and are recently emerging also for more compact embedded designs~\cite{hager2024metis,modha2023northpole}.
The software scalability challenge, however, still stands: closed architectures with limited internal visibility hinder research on this aspect; whereas academic efforts, such as Gemmini~\cite{genc2021gemmini}, are mostly focused on GEMM kernels and cannot be considered end-to-end programmable systems.

In this work, we aim at pushing forward the discussion on this class of systems by proposing an open-source research platform for physical AI mesh-of-tiles architectures; a simple yet effective domain-specific language (DSL) to enable compact, human-readable but high-utilisation programming of the platform; and an evaluation on a significant set of physical AI workloads.
Specifically, our contribution is threefold:

\begin{figure*}[t]
\centering
\subfloat[4$\times$4 mesh of tiles and L2.\label{fig:arch-mesh}]{\raisebox{0.033\textwidth}{\includegraphics[width=0.35\textwidth]{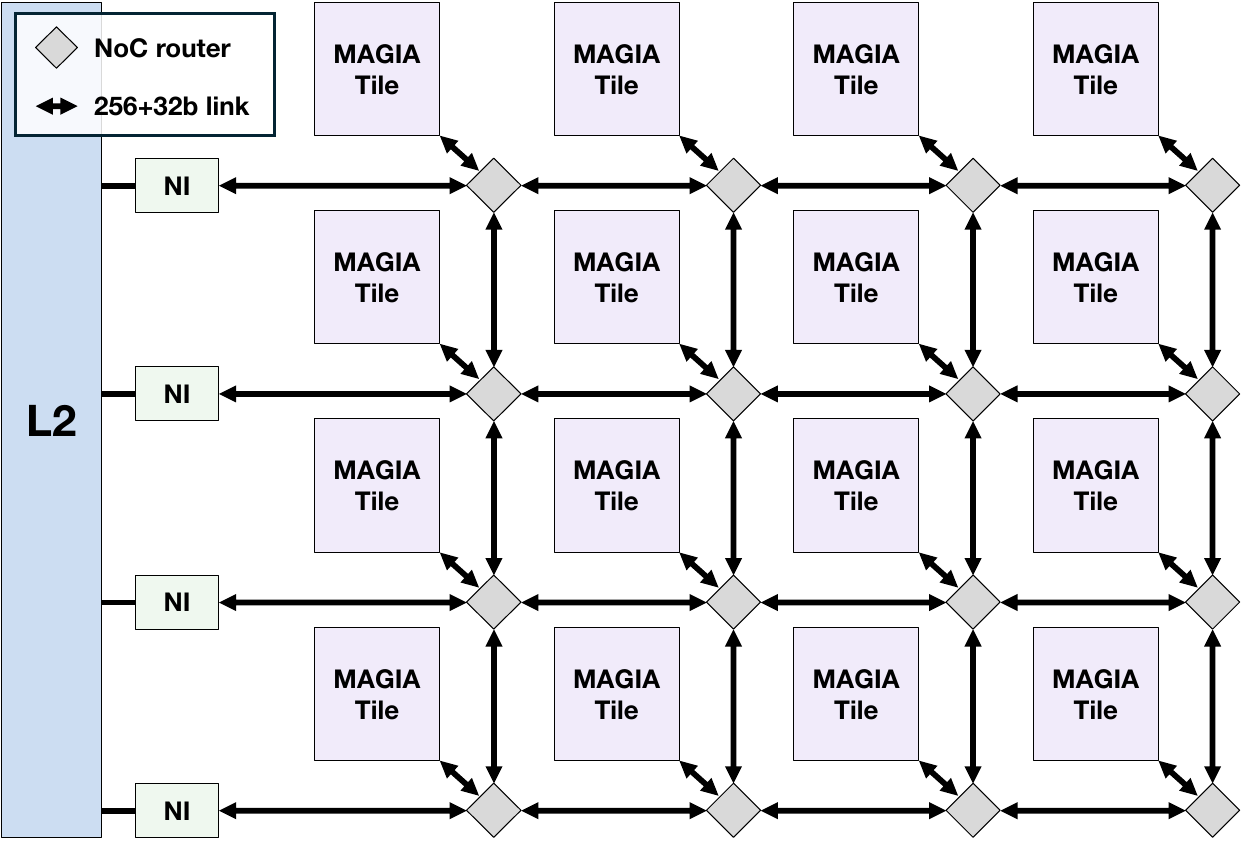}}}%
\hfill
\subfloat[MAGIA tile.\label{fig:arch-tile}]{\includegraphics[width=0.62\textwidth]{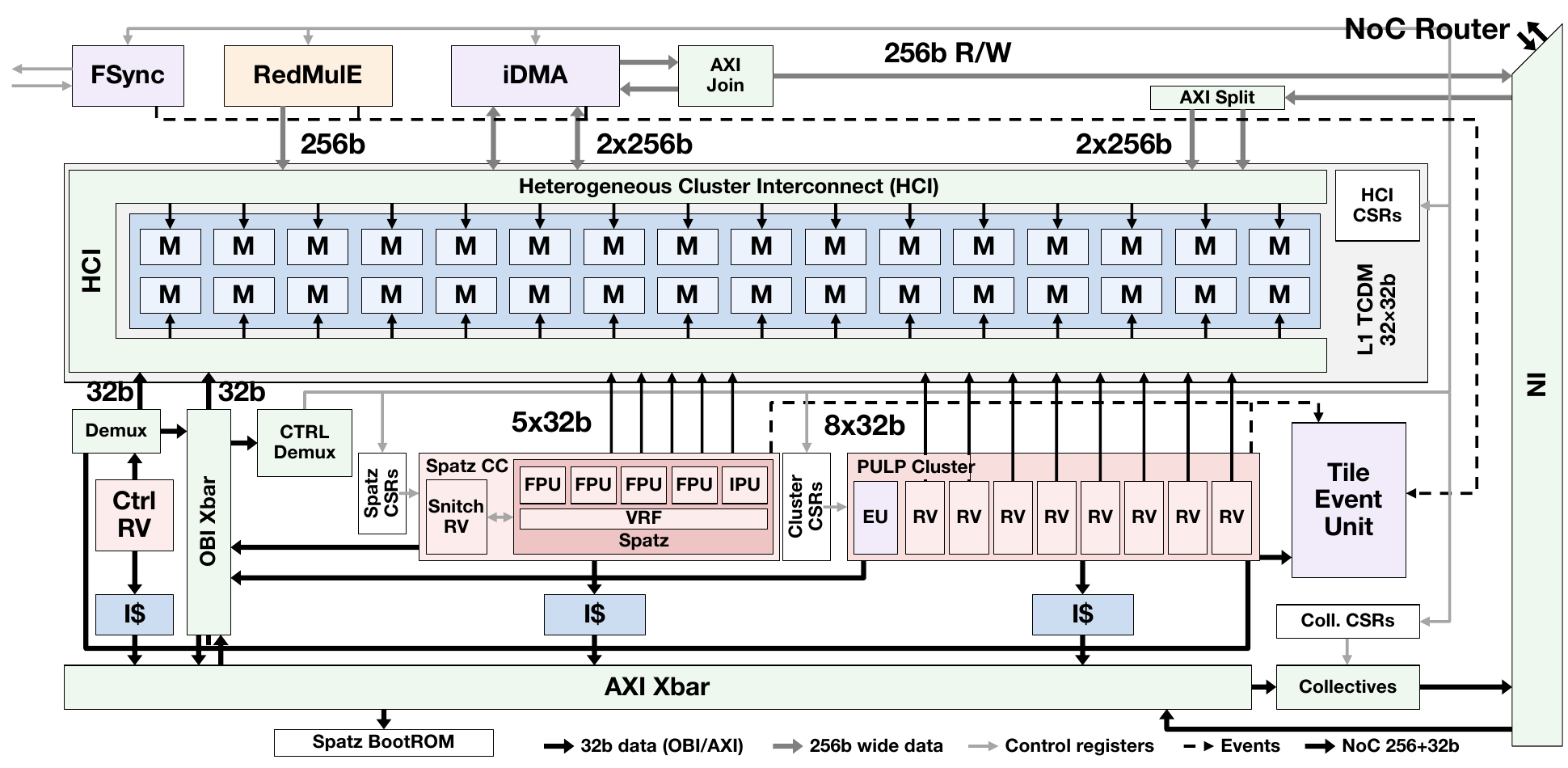}}
\caption{MAGIA architecture. (a) The L2 sits on the west side of the mesh; the four tiles of a row reach it through one network interface (NI) and share a 256+32b link. (b) Each tile couples a RedMulE tensor unit, a Spatz vector unit, a PULP cluster and an iDMA engine around a shared L1 TCDM.\label{fig:arch}}
\end{figure*}

\begin{itemize}
\item we introduce \textbf{MAGIA}, a \textit{Mesh Architecture for Generative Intelligence Acceleration}~\cite{isachi2025fractalsync}.
MAGIA is a parametric, open-source mesh-of-tiles architecture built on heterogeneous tiles that pair a tensor unit based on RedMulE~\cite{tortorella2023redmule}, a Spatz RISC-V vector unit (\texttt{Zve32d})~\cite{cavalcante2022spatz}, and a PULP cluster~\cite{conti2024marsellus} around a single shared L1 memory. MAGIA is available open-source as both synthesisable SystemVerilog RTL and a simulator, based on GVSoC\footnote{\url{https://github.com/pulp-platform/magia-sdk}};
\item we define a compact DSL for bulk synchronous parallel (BSP) programming of MAGIA, called \textbf{mgc} (pronounced ``\textit{magic}''). \textit{mgc} expresses the parallelisation and pipelining of a layer over the mesh (tiling, blocking, data distribution and inter-tile exchanges) in a compact form without hiding low-level details from the programmer;
\item we contribute a design-space exploration of the tensor-unit size, the vector-unit size, the L1 size and the NoC bandwidth, run on a set of complete fp16 benchmarks from vision, robot policy, language and planning application domains.
\end{itemize}

In the remainder of this work, we show how MAGIA provides an optimised baseline for research on emerging physical AI acceleration architectures and technologies.

\section{Platform and Methods}
\label{sec:method}

\subsection{MAGIA architecture}

MAGIA is organised as a parametric-size mesh of compute tiles (Fig.~\ref{fig:arch-mesh}).
Tiles and the shared L2 are connected by a network-on-chip based on the open-source FlooNoC~\cite{fischer2025floonoc}, using a 2-D mesh topology with one router per tile and a network interface (NI) exposing wide (parametric, 256b by default) and narrow (32b) AXI ports as physically separate channels. 
Wide channel traffic is dedicated to the bulk transfers from DMA engines, whereas the narrow channel feeds the load/store traffic from the cores and instruction cache refills, so that short, latency-critical accesses are not queued behind bulk data.
The L2 is attached to the west edge of the mesh through one NI per row and is organised as a memory island~\cite{leone2026chimera}.
Global barriers are handled by FractalSync~\cite{isachi2025fractalsync}, a dedicated H-tree synchronisation network.
The NoC also supports collective operations~\cite{colagrande2026collectives}, i.e., multicast on the wide channel and reductions on the narrow channel.

Each tile (Fig.~\ref{fig:arch-tile}) is organised as a heterogeneous cluster built around a multi-banked L1 tightly coupled data memory (TCDM), which all units reach through the Heterogeneous Cluster Interconnect (HCI)~\cite{mazzola2026hci}.
The HCI provides concurrent memory access to three distinct compute engines, which are meant to tackle different phases and workloads of physical AI applications:
\begin{itemize}
  \item a \textit{tensor processor}, based on the RedMulE~\cite{tortorella2023redmule} architecture. RedMulE is a semi-systolic array of $H\times W$ (default $8\times 8$) 16b floating-point fused multiply-add (FMA) units. 
  \item a \textit{vector processor}, based on Spatz~\cite{cavalcante2022spatz}, a compact short-vector RISC-V vector unit (implementing part of the \texttt{Zve32d} specification) driven by a Snitch core. Its vector length (VLEN) and number of lanes are parametric, defaulting to 4 lanes and VLEN=256.
  \item a \textit{parallel processor} based on a PULP cluster of 8 OpenHW Group CV32E40P cores~\cite{conti2024marsellus}.
\end{itemize}

Data movement in/out of the tile through the wide NoC port is enabled by a tile-level iDMA~\cite{benz2024idma}, a modular DMA engine that moves 1-D and 2-D blocks between the local L1, the L2 and the L1 of other tiles (with full visibility on the mesh memory map).
To orchestrate the operation of the tile's compute and data movement units, the tile includes a \textit{control core} based on the OpenHW Group CV32E40X\footnote{\url{https://github.com/openhwfoundation/cv32e40x}} microarchitecture.
Orchestration is aided by a tile-level event unit that collects the completion events of the compute engines, of the NoC collectives and of FractalSync.

The MAGIA architecture template is further extensible and parametric, enabling the insertion of other accelerator architectures compatible with the HWPE template in place of RedMulE or next to it.
Moreover, a MAGIA tile instantiation can drop compute elements that are not application-relevant.
For the remainder of this work, we focus on an instantiation with fp16/bf16 compute units (RedMulE, Spatz) as a compromise between efficiency and accuracy for physical AI applications.
Balboni~et~al.~\cite{balboni2026magiav} report preliminary GF12nm implementation data for a tile similar to our target with 1~MiB of L1, a RedMulE 8$\times$24 and a 4-lane Spatz: it reaches 769~MHz in the worst-case corner (0.72~V), with 1.69~mm$^2$ of area after place-and-route, and consumes about 175~mW at the nominal 0.8~V on a 96$\times$96 matrix multiplication on RedMulE (259~GFLOPS at $\sim$1.5~TFLOPS/W).

\subsubsection*{Related architectures}
Most commercial AI accelerators (beyond GPUs) follow the mesh-of-tiles template.
In the data centre, Tenstorrent Wormhole and Blackhole~\cite{vasiljevic2021tenstorrent,vasiljevic2024blackhole} arrange Tensix cores, each with small RISC-V control cores, a matrix and a vector engine and a local SRAM, in a 2-D grid connected by NoCs.
Meta MTIA~\cite{firoozshahian2023mtia} uses a grid of processing elements combining RISC-V cores with fixed-function dot-product and SIMD units.
Microsoft Maia~100~\cite{xu2024maia} groups tiles with tensor and vector units into clusters.
Cerebras~\cite{lie2023cerebras} extends the mesh to a whole wafer.
At lower power, the AMD Ryzen AI NPU~\cite{rico2024xdna} is a 2-D array of AI Engine tiles, VLIW vector processors with local memory linked by a stream interconnect, while Axelera Metis~\cite{hager2024metis} and IBM NorthPole~\cite{modha2023northpole} replicate cores built around digital in-memory or near-memory matrix units.
All of these designs are closed at the hardware level (although some, such as Tenstorrent and AMD, open their software stacks), so the trade-offs between the tile's compute, its memory and the NoC can only be inferred from published results.

Open academic designs, on the other hand, mostly focus on a single matrix engine, such as Gemmini~\cite{genc2021gemmini} or OpenGeMM~\cite{yi2025opengemm}.
Within the PULP platform project, several efforts have targeted more programmable multi-tile systems: Occamy~\cite{paulin2024occamy}, a silicon-proven dual-chiplet manycore for HPC and ML workloads, built from clusters of Snitch cores with a hierarchical interconnect; and SoftHier~\cite{zhang2025flatattention,zhang2026flatattention}, a parameterisable architectural model of large mesh-of-tiles accelerators with tensor and vector units, built on GVSoC and used to co-design dataflows and NoC collectives.
MAGIA builds on these efforts, contributing an open mesh-of-tiles template whose RTL, GVSoC model and SDK are developed together and kept consistent.

\begin{figure}[t]
\begin{lstlisting}[numbers=left, numberstyle=\tiny\color{gray}, numbersep=4pt, xleftmargin=1.2em, escapeinside={(*@}{@*)}]
M, N, K = sizes("M_SIZE", "N_SIZE", "K_SIZE")
X = l2("X", (M, N), fp16)
W = l2("W", (N, K), fp16)
Y = l2("Y", (M, K), fp16)
T = define(64)

@kernel("mgc_mm_os", check=(Y, Z), tol=0x11)
def mm_os():
  for y_id, x_id in tiles(): (*@\label{lst:mgc_tile_loop}@*)
    th = y_id.split(M)  # rows of Y on this tile (*@\label{lst:mgc_split}@*)
    tw = x_id.split(K)  # cols of Y on this tile
    y = L1.single_buffer(Y[th, tw]) (*@\label{lst:mgc_single_buffer}@*)
    x = L1.multi_buffer(X[th, 0:T]) (*@\label{lst:mgc_multi_buffer}@*)
    w = L1.multi_buffer(W[0:T, tw])
    ev = redmule.events()
    idma.load(y, Y[th, tw]).wait()
    for i in pipeline(N // T): (*@\label{lst:mgc_pipeline}@*)
      with stage(0):  # load blocks i (*@\label{lst:mgc_stage}@*)
        ex = idma.load(x[i], X[th, i*T:(i+1)*T])
        ew = idma.load(w[i], W[i*T:(i+1)*T, tw])
      with stage(1):  # queue job i on them
        redmule.enqueue(x[i], w[i], y,
                        op=GEMM, event=ev[i])
        ex.wait(); ew.wait()
        redmule.commit_start()
      with stage(2):  # wait for job i
        ev[i].wait()
    idma.store(Y[th, tw], y).wait()
\end{lstlisting}
\vspace{4pt}
\centering
{\footnotesize
\setlength{\tabcolsep}{3.5pt}
\begin{tabular}{lcccccc}
\toprule
step & prol. & 0 & 1 & 2 & 3 & 4 \\
\midrule
stage 0 (load) & $i{=}0$ & $i{=}1$ & $i{=}2$ & $i{=}3$ & -- & -- \\
stage 1 (queue job) & -- & $i{=}0$ & $i{=}1$ & $i{=}2$ & $i{=}3$ & -- \\
stage 2 (wait job) & -- & -- & $i{=}0$ & $i{=}1$ & $i{=}2$ & $i{=}3$ \\
\bottomrule
\end{tabular}}
\caption{Output-stationary GEMM $Y \mathrel{+}= X\cdot W$ as an mgc kernel.}
\label{fig:mgc}
\end{figure}

\subsection{mgc domain-specific language}
\label{sec:mgc}

The software development kit (SDK) for MAGIA enables writing C programs that exploit MAGIA with full low-level access to the entire platform memory map, which enables targeting any programming paradigm that can be expressed using the tile and mesh features: for example, bulk synchronous parallel (BSP), systolic, or dataflow.
Achieving high performance on any MAGIA application requires simultaneous and concurrent usage of multiple engines in each tile (e.g., RedMulE, Spatz, and iDMA, orchestrated by the control core), which requires software pipelining in each tile with another layer of coordination at mesh level.
Writing a MAGIA application by hand means that the programmer must manually take into account \textit{i)} spatial blocking of inputs/outputs on the tiles; \textit{ii)} the rotation of multiple buffers; \textit{iii)} RedMulE, iDMA and Spatz job queues, managed with events; and \textit{iv)} synchronisation with other tiles.

To make complex pipelined schedules more straightforward to write and to read, we introduce \textit{mgc} (``magic''), a DSL that exposes pipelining, multiple buffering, and event-based queues while abstracting bookkeeping details, such as keeping track of the index variables of pipelined loops.
mgc uses the syntax of Python, which is parsed using the \texttt{ast} library and then translated into an xDSL~\cite{fehr2025xdsl} IR dialect.
The semantics of mgc is centred on a BSP paradigm\footnote{mgc also has experimental support for a systolic paradigm.}.
mgc makes two assumptions on the program running on the mesh:
\begin{enumerate}
  \item all tiles execute the same program (single-program multiple data stream -- SPMD);
  \item the L1 TCDM of all tiles holds identically shaped buffers in the same relative locations of their local L1, to host local blocks of data.
\end{enumerate}
In exchange for these assumptions, in mgc:
\begin{enumerate}
  \renewcommand{\labelenumi}{\alph{enumi})}
  \item tile-level spatial blocking of tensors is automatised;
  \item software pipelines are defined explicitly;
  \item multiple buffering in software pipelines is automatic;
  \item asynchronous execution and synchronisation are exposed to the programmer;
  \item data transfers can be performed both from L2 to each tile's L1 and from a tile's L1 to another tile's L1;
  \item generic tile-level kernels running on the control core, on Spatz, or on the PULP cluster can be called at any point.
\end{enumerate}
The xDSL-based compiler progressively lowers the mgc program into a full-C source code that uses the MAGIA SDK primitives, introducing the boilerplate code to handle multiple buffering, pipelining, data transfers and event management, but without otherwise changing the program semantics.

Fig.~\ref{fig:mgc} shows a simple mgc program (an output-stationary GEMM).
Inputs / outputs are defined as \mgc{l2} buffers \mgc{X}, \mgc{W}, \mgc{Y} visible to the program.
The main body of the program is described using a Python function's syntax marked \mgc{@kernel}.
All mgc programs include a spatial loop over all the mesh's tiles (\mgc{for y_id, x_id in tiles()}, line~\ref{lst:mgc_tile_loop}).
The content of the loop runs SPMD-style on all tiles.
To perform tensor blocking on dimension \mgc{M}, the \mgc{.split(M)} method can be used on a tile index (line~\ref{lst:mgc_split}).
L2 tensors can be sliced into a \textit{view} using the \texttt{numpy} syntax, which is often used to size L1 buffers tied to them: using the \mgc{multi_buffer} syntax, the programmer can indicate that they want to use a buffer for multiple software pipeline stages (line~\ref{lst:mgc_multi_buffer}).

\begin{table}[t]
\centering
\caption{Architectural parameters of the design-space exploration.}
\label{tab:params}
\setlength{\tabcolsep}{4pt}
\begin{tabular}{ll}
\toprule
Parameter & Values \\
\midrule
Mesh size                 & 4$\times$4 \\
RedMulE $H\times W$       & 8$\times$8, 16$\times$16 \\
Spatz VLEN$\times$lanes   & 256$\times$4, 512$\times$8, 1024$\times$16 \\
L1 TCDM size              & 256~KiB, 512~KiB, 1~MiB \\
Wide NoC width            & 256b, 512b, 1024b \\
\bottomrule
\end{tabular}
\end{table}

To define a software-pipelined loop, mgc uses a for-loop syntax: \mgc{for i in pipeline(N)} opens a pipeline region indexed by \mgc{i} and of duration \mgc{N} (line~\ref{lst:mgc_pipeline}).
The programmer defines explicitly operations happening in a given stage with the syntax \mgc{with stage(n)}, where \mgc{n} is the stage number (line~\ref{lst:mgc_stage}).
Stages can be intermixed to encode inter-stage dependencies explicitly.
The mgc compiler takes care of matching events, multiple buffers, etc. with the correct pipeline stage based on the pipeline index \mgc{i}.
\mgc{pipeline} works under the assumption that a pipelined loop can be transformed into a sequential one by reordering code in stage order (when stages are interleaved), and removing explicit staging.

DMA loads (\mgc{idma.load}) and stores (\mgc{idma.store}) are treated explicitly.
Stores may target the copy of a buffer on another tile, using relative (\mgc{b.at_rel(dy, dx)}) or absolute indexing (\mgc{b.at(y, x)}).
Stores can also target all other tiles of the same row or column (\mgc{b.row}, \mgc{b.col}), which exploits the NoC's multicast capabilities.
Multi-dimensional iDMA transfers are managed automatically from buffer views.
DMA operations are asynchronous and return an event that must be explicitly waited for with the \mgc{.wait} method.
Tensor accelerator operations are split into three steps: enqueueing a job (\mgc{redmule.enqueue}), committing/starting it (\mgc{redmule.commit_start}) and waiting for it (\mgc{ev.wait}).
In the Fig.~\ref{fig:mgc} example, each tile keeps its block of \mgc{Y} in L1 and iterates over the reduction dimension in blocks of size \mgc{T}: in stage 0 it loads a block of \mgc{X} and \mgc{W}; one step later, in stage 1, it enqueues the RedMulE job on that block and starts it once the block has landed; in stage 2 it waits for the job.
In a steady-state step the tile thus loads block \mgc{i+2} while RedMulE enqueues a job on block \mgc{i+1} and the job on block \mgc{i} completes.

\subsubsection*{Related programming models}
While much simpler, mgc draws on many other DSLs that expose similar characteristics.
Triton~\cite{tillet2019triton} and Pallas\footnote{\url{https://docs.jax.dev/en/latest/pallas/}} run one block-level program per tile in SPMD style, and TileLang~\cite{wang2025tilelang} adds loops pipelined over a given number of stages; in all three, the stages are derived by the compiler for a single GPU streaming multiprocessor or TPU core, and tiles cannot exchange data horizontally.
IRON~\cite{hunhoff2025iron}, which targets AMD Ryzen AI NPUs, programs each AI Engine tile separately and connects tiles with object FIFOs whose depth sets the number of buffers; Tenstorrent TT-Metalium~\cite{vasiljevic2024blackhole} splits the work of each Tensix core into reader, compute and writer kernels linked by circular buffers; in both, the pipeline is written by hand as producer/consumer code with explicit acquire and release of buffer slots -- a more flexible (but also more complex) mechanism than the pipeline concept used by mgc.
mgc differs primarily in making the pipeline stages explicit and in treating stores to the buffers of other tiles, including row and column multicast, as first-class operations.
Both are conscious design choices to leave programmers full direct access to the hardware's capabilities.

\begin{figure*}[t]
\centering
\includegraphics[width=0.97\textwidth]{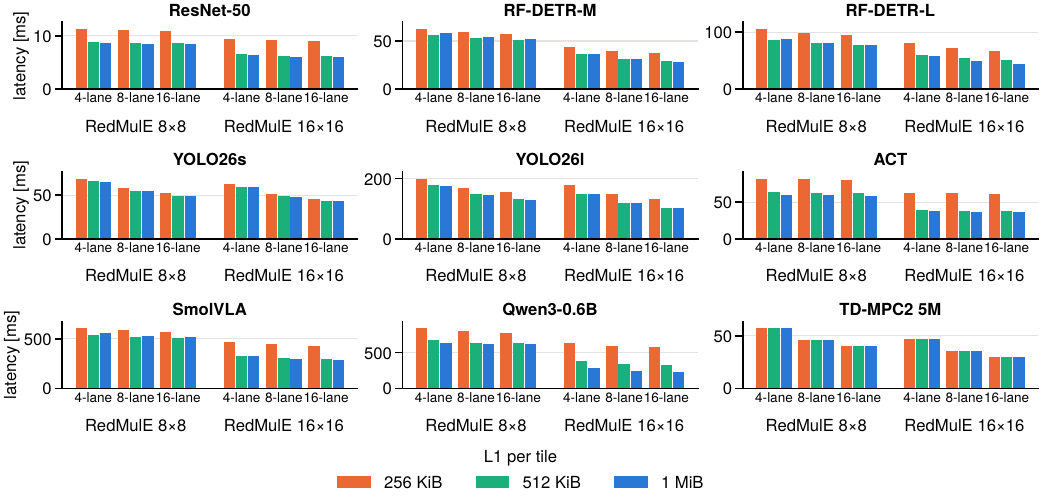}
\caption{End-to-end latency per inference at 1~GHz sweeping RedMulE configuration, L1 size, and Spatz VLEN / number of lanes.
x: Spatz VLEN (256$\times$4, 512$\times$8, 1024$\times$16 VLEN$\times$lanes), grouped by RedMulE configuration; bar colour: L1 per tile.\label{fig:e2e}}
\end{figure*}

\section{Experimental Results}

\begin{table}[t]
\centering
\caption{Target workloads (fp16).}
\label{tab:workloads}
\setlength{\tabcolsep}{3pt}
\begin{tabular}{llrrl}
\toprule
Category & Network & Params & GMAC & Input \\
\midrule
\multirow{5}{*}{vision} & ResNet-50~\cite{he2016resnet}          & 25.6M  & 4.1  & 224$\times$224 \\
 & RF-DETR-M~\cite{robinson2025rfdetr}    & 33.7M  & 40   & 576$\times$576 \\
 & RF-DETR-L~\cite{robinson2025rfdetr}    & 33.9M  & 65   & 704$\times$704 \\
 & YOLO26s~\cite{yolo26}                  & 9.5M   & 10   & 640$\times$640 \\
 & YOLO26l~\cite{yolo26}                  & 24.8M  & 44   & 640$\times$640 \\
\midrule
\multirow{2}{*}{\shortstack[l]{robotic\\policy}} & ACT~\cite{zhao2023act}                 & 80M    & 35   & 2$\times$480$\times$640 \\
 & SmolVLA~\cite{shukor2025smolvla}       & 450M   & 424  & 3$\times$512$\times$512, 241 tok. \\
\midrule
LM & Qwen3-0.6B~\cite{qwen3}      & 0.6B   & 572  & 1024 tokens \\
\midrule
planning & TD-MPC2 5M~\cite{hansen2024tdmpc2}     & 5M     & 18   & state; 512 MPPI samples \\
\bottomrule
\end{tabular}
\end{table}

\subsection{Setup}
To enable the execution of large layers with minimal loss of timing accuracy, we used an internal version of GVSoC calibrated on an automatically generated set of tests for $\leq 1\%$ cycle error compared to the MAGIA RTL.
The simulator can be configured in terms of mesh size, RedMulE configuration, Spatz configuration, L1 size, and NoC width.
We targeted a 4$\times$4 mesh configuration and swept the other parameters (Table~\ref{tab:params}).
We assume a 1~GHz operating frequency for the mesh.
We made a few simplifying assumptions with the objective of enabling our design space exploration for the sizing of the MAGIA tiles: we model an unlimited-size L2 and we execute only single layers, neglecting overheads due to inter-layer code.
We leave proper memory management at L2 and beyond and inter-layer code to future work using tools such as Deeploy~\cite{scherer2024deeploy} to generate the proper glue code.

We ran nine networks from the vision, robotic policy, language modelling, and planning application domains; their main parameters are listed in Table~\ref{tab:workloads}.
We ran all kernels with no batching and at fp16 precision.
We excluded a few layers (namely, deformable sampling, top-k, MPPI sampling, embedding lookups) that do not yet have a MAGIA implementation; we implemented the rest in mgc, C, and \texttt{Zve32d} assembly.
For ACT, a visuomotor imitation-learning policy, one inference outputs a full chunk of 100 actions.
For SmolVLA, we account for SigLIP and the first 16 SmolLM2 layers on three 512$\times$512 views (64 tokens each), plus the action expert run for 10 flow-matching steps on a chunk of 50 actions.
For Qwen3, we consider only the prefill of a 1024-token sequence.
Finally, for TD-MPC2 we consider one environment step, i.e., MPPI planning with 6 iterations of 512 samples over a horizon of 3.

All kernels written with mgc have been optimised to enable as high utilisation as possible, employing software pipelining, output-stationary GEMMs using RedMulE, spatial blocking over tiles, and (where necessary) temporal blocking to enable working with smaller L1 than what the spatial blocking requires.
Convolutional layers employ a partial \textit{im2col} scheme that expands each row only along the horizontal filter dimension, and remap the linear part of the layer to RedMulE jobs.
Multi-head self attention (MHSA) and grouped-query attention (GQA) layers fuse input projections, head-wise attention computation and output projections in a single mgc layer, split into three pipelines executed back-to-back.
Spatz is used for all computations that do not map to RedMulE, such as softmax, ReLU, GELU, SiLU, element-wise operators and pooling.
It is also used to run depthwise convolutions.

\begin{figure*}[t]
\centering
\includegraphics[width=0.97\textwidth]{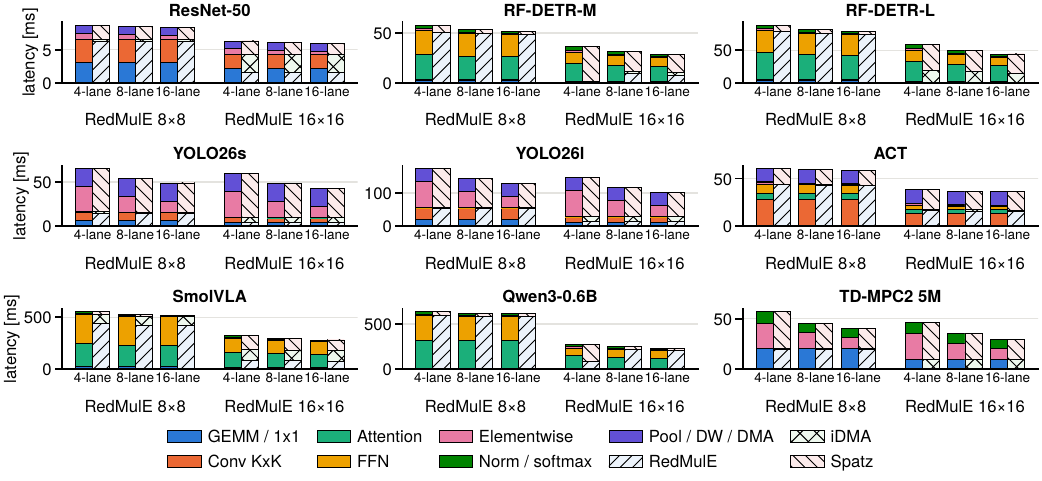}
\caption{Latency by operator class (left bars of each pair) and by dominant engine (right bars, hatched) at L1 1~MiB.
x: Spatz VLEN (256$\times$4, 512$\times$8, 1024$\times$16 VLEN$\times$lanes), grouped by RedMulE configuration.\label{fig:opclass}}
\end{figure*}

\subsection{End-to-end latency}
\label{sec:sweep}

Fig.~\ref{fig:e2e} shows the latency of the nine workloads over the 18 configurations considered; we sweep all parameters of Table~\ref{tab:params} except for the NoC width.
First and foremost, for these applications there is no noticeable advantage in using a larger 1~MiB L1 over the 512~KiB parametrisation, whereas moving from 256~KiB to 512~KiB results in a geometric mean 1.24$\times$ speedup, well visible in all benchmarks except for TD-MPC2, which always fits in 256~KiB with no temporal blocking.
Second, moving from an 8$\times$8 RedMulE configuration to a 16$\times$16 one results in a 4$\times$ peak performance improvement, but a much lower actual improvement: geometric mean 1.28$\times$ at 256~KiB of L1, which grows to 1.54$\times$ for 1~MiB (as larger workloads can be offloaded to RedMulE).
We attribute this to the difficulty of feeding the accelerator with data and to suboptimalities of the RedMulE architecture, analysed below.
Third, increasing the VLEN and number of lanes of Spatz (which scale together) results in a geometric mean speedup of 1.12$\times$ from 4 to 8 lanes and only 1.07$\times$ from 8 to 16 lanes.

We can understand these effects more clearly through Fig.~\ref{fig:opclass}, which fixes L1 to 1~MiB and shows how latency is divided between classes of operators and dominant engine.
Even when networks are Spatz-dominated, which is often the case in larger RedMulE configurations (particularly due to the effect of softmax in MHSA/GQA layers), increasing the number of lanes yields diminishing returns.
iDMA-dominated layers are not affected by any design parameter that we sweep in Fig.~\ref{fig:opclass}.
In some cases (RF-DETR-M, Qwen3) we can observe that a fraction of layers flip from being Spatz-dominated to RedMulE-dominated in the 16$\times$16 configuration when moving from 4 to 8 lanes; however, the overall impact on latency is small due to the fact that their latencies were already practically matched.

\subsection{Roofline analysis}
\label{sec:roofline}
\begin{figure*}[t]
\centering
\includegraphics[width=0.97\textwidth]{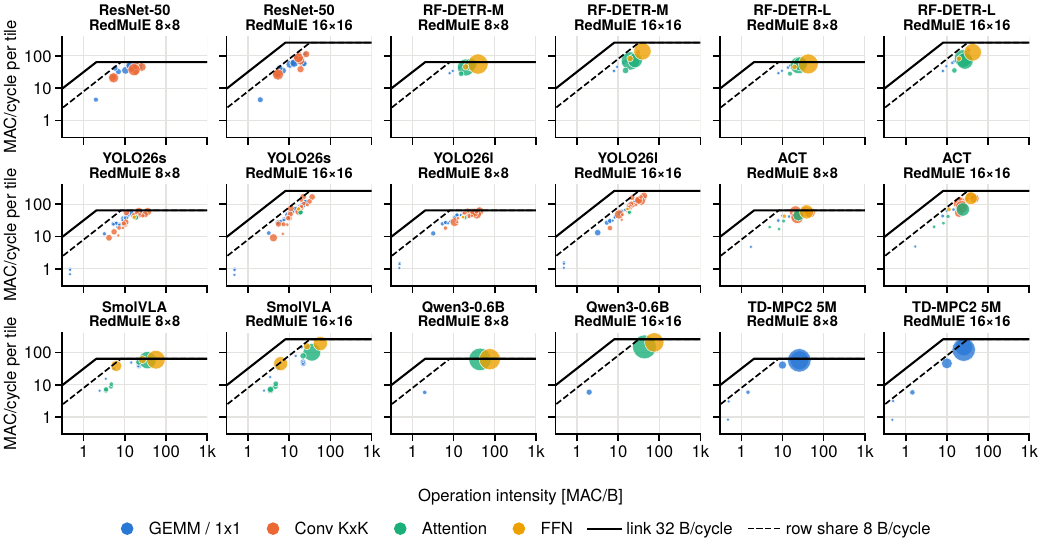}
\caption{Per-tile roofline (Spatz 512$\times$8, L1 1~MiB).
Bubble area is proportional to the per-layer share of end-to-end latency.\label{fig:roofline}}
\end{figure*}

A deeper set of architectural considerations can be made by looking at the per-tile roofline plots shown in Fig.~\ref{fig:roofline}; we consider the RedMulE peak only and treat Spatz operations as overheads.
Whereas the NoC link grants 32~B/cycle, the fact that for most operators tiles on the same row share the same L2 network interface means that they experience, on average, 1/4 of the overall bandwidth, which is indicated in the plot as a row-share of 8~B/cycle.
With the 8$\times$8 array, most layers sit close to the compute roof of 64~MAC/cycle.
With the 16$\times$16 array, the layers typically stay below the 256~MAC/cycle peak; they follow a diagonal that lies under the row-share roof (8~B/cycle).

GEMM and FFN layers are typically very near to their limit performance; the main exceptions are \textit{i)} very small GEMMs that cannot effectively overlap computation and data transfer with multiple buffering; and \textit{ii)} GEMMs with one dimension so small that they hit limits of the RedMulE microarchitecture, which is systolic and has a minimum fixed latency.
Both effects have a similar correlation with operational intensity as the one given by memory boundedness, resulting in practice in many layers aligning to a lower diagonal than 8~B/cycle.
Other layers, such as Conv and Attention, show the same effects but are in some cases also bound by Spatz performance, which limits their peak MAC/cycle.

\subsection{NoC width}
\label{sec:noc}

\begin{table}[t]
\centering
\caption{Latency [ms] versus NoC width (RedMulE 16$\times$16, Spatz 512$\times$8), speedup over 256b in parentheses.}
\label{tab:noc}
\setlength{\tabcolsep}{2.5pt}
\begin{tabular}{llccc}
\toprule
L1 & Network & 256b & 512b & 1024b \\
\midrule
\multirow{10}{*}{\rotatebox{90}{256 KiB}}
 & ResNet-50  & 9.2   & 6.9 (1.33$\times$)  & 6.6 (1.39$\times$) \\
 & RF-DETR-M  & 40.0  & 32.7 (1.22$\times$)  & 32.1 (1.25$\times$) \\
 & RF-DETR-L  & 72.1  & 60.3 (1.20$\times$)  & 59.6 (1.21$\times$) \\
 & YOLO26s    & 51.7  & 48.0 (1.08$\times$)  & 47.5 (1.09$\times$) \\
 & YOLO26l    & 147.4 & 136.9 (1.08$\times$)  & 135.5 (1.09$\times$) \\
 & ACT        & 62.2  & 56.1 (1.11$\times$)  & 55.3 (1.13$\times$) \\
 & SmolVLA    & 442.3 & 302.2 (1.46$\times$)  & 289.6 (1.53$\times$) \\
 & Qwen3-0.6B & 591.2 & 477.4 (1.24$\times$)  & 478.3 (1.24$\times$) \\
 & TD-MPC2 5M & 35.0  & 31.3 (1.12$\times$)  & 30.4 (1.15$\times$) \\
 \cmidrule(l){2-5}
 & \textbf{Geom. mean} & -- & \textbf{(1.20$\times$)} & \textbf{(1.22$\times$)} \\
\midrule
\multirow{10}{*}{\rotatebox{90}{512 KiB}}
 & ResNet-50  & 6.3   & 4.6 (1.38$\times$)  & 4.3 (1.47$\times$) \\
 & RF-DETR-M  & 31.6  & 27.3 (1.16$\times$)  & 26.6 (1.19$\times$) \\
 & RF-DETR-L  & 54.3  & 42.9 (1.27$\times$)  & 42.1 (1.29$\times$) \\
 & YOLO26s    & 48.5  & 45.2 (1.07$\times$)  & 44.6 (1.09$\times$) \\
 & YOLO26l    & 118.8 & 110.3 (1.08$\times$)  & 108.7 (1.09$\times$) \\
 & ACT        & 38.3  & 34.8 (1.10$\times$)  & 34.1 (1.12$\times$) \\
 & SmolVLA    & 303.5 & 238.0 (1.28$\times$)  & 226.4 (1.34$\times$) \\
 & Qwen3-0.6B & 344.9 & 297.6 (1.16$\times$)  & 295.6 (1.17$\times$) \\
 & TD-MPC2 5M & 35.0  & 31.3 (1.12$\times$)  & 30.4 (1.15$\times$) \\
 \cmidrule(l){2-5}
 & \textbf{Geom. mean} & -- & \textbf{(1.17$\times$)} & \textbf{(1.21$\times$)} \\
\bottomrule
\end{tabular}
\end{table}

We remark that, when accounting for the effects described above, our results show that overall the mgc paradigm we propose can extract a level of performance close to the architectural peak.
Pushing performance further requires larger NoC/memory bandwidth and/or aggressive multicasting to share data between tiles.
We investigate the impact of the former change in Table~\ref{tab:noc}, which quantifies the speedup of a wider datapath (NoC links, tile crossbar, iDMA, L2 ports) with 16$\times$16 RedMulE.
Doubling the width to 512b recovers most of the available gain; interestingly, 1024b adds at most 7\%, which shows that most layers are not memory-bound already at 512b.
This balance, of course, would change if we integrated higher-performance accelerators and/or transferred data in a more compressed format.

\section{Conclusion \& Discussion}

\begin{table}[t]
\centering
\caption{Inference rate [Hz] at 1~GHz. Base: RM 8$\times$8, Spatz 512$\times$8, 1~MiB L1, 256b NoC. Best: fastest in Table~\ref{tab:noc}. Green: at or above the target; yellow: at least 0.5$\times$ the target; red: below 0.5$\times$.}
\label{tab:rates}
\setlength{\tabcolsep}{4pt}
\begin{tabular}{lrrr}
\toprule
\textbf{Network} & \textbf{Base} & \textbf{Best} & \textbf{Target} \\
\midrule
ResNet-50  & \cellcolor{tabG}117.6~Hz & \cellcolor{tabG}233.3~Hz & 30~Hz~\cite{redmon2016yolo} \\
RF-DETR-M  & \cellcolor{tabY}18.6~Hz & \cellcolor{tabG}37.6~Hz & 30~Hz~\cite{redmon2016yolo} \\
RF-DETR-L  & \cellcolor{tabR}12.3~Hz & \cellcolor{tabY}23.7~Hz & 30~Hz~\cite{redmon2016yolo} \\
YOLO26s    & \cellcolor{tabY}18.4~Hz & \cellcolor{tabY}22.4~Hz & 30~Hz~\cite{redmon2016yolo} \\
YOLO26l    & \cellcolor{tabR} 6.9~Hz & \cellcolor{tabR} 9.2~Hz & 30~Hz~\cite{redmon2016yolo} \\
ACT        & \cellcolor{tabR}16.8~Hz & \cellcolor{tabY}29.4~Hz & 50~Hz~\cite{zhao2023act} \\
SmolVLA    & \cellcolor{tabY} 1.9~Hz & \cellcolor{tabG} 4.4~Hz &  3~Hz~\cite{black2025rtc} \\
Qwen3-0.6B (prefill) & \cellcolor{tabY} 1.6~Hz & \cellcolor{tabG} 3.4~Hz &  2~Hz~\cite{mlperf51} \\
TD-MPC2 5M & \cellcolor{tabR}21.9~Hz & \cellcolor{tabY}32.9~Hz & 50~Hz~\cite{hansen2022tdmpc} \\
\bottomrule
\end{tabular}
\end{table}

As discussed in Section~\ref{sec:intro}, our purpose here is primarily to share our results as an open baseline upon which researchers can build more complex new experiments.
Our results, summarised in Table~\ref{tab:rates} as baseline and best-case inference rates, show that indeed the architecture of MAGIA and the relatively simple programming strategy we propose achieve a level of performance compatible with real-world application scenarios, or not far from it.
We remark that these results are achieved under conservative assumptions on data representation, without aggressive quantisation and pruning schemes or even a relatively ``relaxed'' 8b integer representation of weights.
In this section, we briefly discuss some of the research directions that we envision for the future that are made possible by MAGIA.

\subsubsection*{Architecture \& Hardware} Optimisations such as more aggressive multicast/collective operator support~\cite{colagrande2026collectives,deng2026torrent}, novel NoC topologies, more aggressive acceleration in the tile, and integration of novel memory technologies (e.g., non-volatile embedded memories or 3D-integrated memories) could be explored to raise both the compute and (effective) bandwidth limits of the current system.
We also foresee a significant space for more aggressive, but still fully programmable, acceleration techniques such as custom vector processor extensions and complete usage of the PULP cluster (not used in this work) to lift the Amdahl bottleneck generated by non-GEMM code.
Many of these architecture research topics (e.g., NoC topology optimisation) also open up many research questions on the physical design side.

\subsubsection*{Software} Schemes such as partitioning tiles or groups of tiles into a dataflow graph could yield better utilisation and less memory traffic, particularly for irregularly sized layers.
Introducing low-level but accessible abstractions to program the mesh can also be used to derive future compilation flows, with conventional compiler frameworks (e.g., based on MLIR) and, potentially, with agentic-AI-driven heuristics for performance optimisation.

\subsubsection*{Applications} We aim to build a platform that can be reconfigured flexibly for several different application scenarios and tailored for both low-power and higher-performance edge AI applications.
In our view, the availability of fully open edge AI hardware operating at a higher performance point than past microcontroller-scale architectures should foster research on applications that, so far, are constrained by power or by compute to operate in a cloud-based setting, such as autonomous robots and drones, on-board processing in small satellites, and assistive wearables, often with poor quality of results especially in latency-sensitive scenarios.

\section*{AI Statement}
We used Claude Opus 5.5 for coding, running simulations, data collection and proofreading, under full supervision by the authors, who take full responsibility for the content.

\bibliographystyle{IEEEtran}
\bibliography{refs}

\end{document}